\documentclass[%
 preprint,
 superscriptaddress,
 amsmath,amssymb,
 aps, physrev, english
floatfix,
]{revtex4-2}

\usepackage{graphicx}
\graphicspath{{figs/}}
\usepackage{dcolumn}
\usepackage{bm}
\usepackage{bbm}

\usepackage[version=4]{mhchem}
\usepackage{acronym} 
\usepackage{longtable}
\usepackage{multirow}
\usepackage[T1]{fontenc}
\acrodef{AHE}[AHE]{anomalous Hall effect}
\acrodef{AHC}[AHC]{anomalous Hall conductivity}
\acrodef{AFM}[AFM]{antiferromagnetic}
\acrodef{ARPES}[ARPES]{angle-resolved photoemission spectroscopy}
\acrodef{BC}[BC]{Berry curvature}
\acrodef{BZ}[BZ]{Brillouin zone}
\acrodef{DFT}[DFT]{density functional theory}
\acrodef{IPR}[IPR]{inverse participation ratio}
\acrodef{HWCC}[HWCC]{hybrid Wannier charge centre}
\acrodef{MAE}[MAE]{magnetocrystalline anisotropy energy}
\acrodef{PBE}[PBE]{Perdew-Burke-Ernzerhof}
\acrodef{SM}[SM]{supplementary material}
\acrodef{SOC}[SOC]{spin-orbit coupling}
\acrodef{TRS}[TRS]{time-reversal symmetry}

\RequirePackage[normalem]{ulem}
\RequirePackage{color}
\definecolor{RED}{rgb}{1,0,0}
\definecolor{BLUE}{rgb}{0,0,1}
\definecolor{orange}{rgb}{1,0.65,0}
\definecolor{green}{rgb}{0,0.6,0}

\begin{document}


\title{Magnetocrystalline anisotropy and N\'{e}el vector reorientation driven by first-order spin-orbit splitting in $p$-type altermagnetic $\alpha$-MnTe}

\author{Oleg Rubel}
\email{Contact author: rubelo@mcmaster.ca}
\affiliation{Department of Materials Science and Engineering, McMaster University, 1280 Main Street West, L8S 4L8, Hamilton, Ontario, Canada}

\author{Marine Balanant}
\affiliation{Univ Rennes, CNRS, Institut des Sciences Chimiques de Rennes -- UMR 6226, F-35000 Rennes, France}

\author{Xavier Rocquefelte}
\affiliation{Univ Rennes, CNRS, Institut des Sciences Chimiques de Rennes -- UMR 6226, F-35000 Rennes, France}

\date{\today}

\begin{abstract}
$\alpha$-MnTe is an altermagnet with a small spontaneous anomalous Hall conductivity, and hole doping has been proposed as a way to enhance it.
Li doping, however, turns the Néel vector from the basal plane to the $c$ axis, where symmetry forbids the anomalous Hall effect.
We show that this reorientation comes from the first-order spin-orbit splitting of the degenerate top of the valence band at the $A$ point.
When the Néel vector turns to the $c$ axis, the valence band edge rises by 0.25~eV.
Li on Mn sites acts as an acceptor that shifts the Fermi energy rigidly into the valence band, and each hole lowers the energy of this orientation by up to the same amount, enough to turn the Néel vector already at a few $10^{19}$~cm$^{-3}$.
Symmetry arguments show that, by the same mechanism, doping an insulating compensated collinear magnet whose band edge is an orbital doublet protected by a rotation axis of order three or higher favours a Néel vector along this axis, where the anomalous Hall effect is forbidden.
\end{abstract}

\maketitle
\acresetall 


\section{Introduction}

Altermagnets are a recently recognized class of materials with compensated collinear magnetic order \cite{Smejkal_PRX_12_2022}.
Crystal symmetries of altermagnetic materials allow momentum-dependent spin polarization even in the absence of \ac{SOC} \cite{Hayami_JPSJ_88_2019, Yuan_PRB_102_2020}.
Crossings that are spin-degenerate in the nonrelativistic band structure can generate a substantial \acl{BC} when \ac{SOC} lifts the degeneracy, and a sizable intrinsic \ac{AHE} when they lie close to the Fermi energy \cite{Smejkal_SA_6_2020, Attias_PRB_110_2024, Benny_arXiv_2608.02416_2026}.
A large \acl{BC}, however, does not guarantee an \ac{AHE}, because symmetry allows a Hall vector only for some orientations of the Néel vector \cite{GonzalezBetancourt_PRL_130_2023, Devaraj_PRB_113_2026}.

Hexagonal \ce{\alpha-MnTe}, whose momentum-dependent spin splitting was already identified by symmetry in the first calculation of its band structure \cite{Sandratskii_PSSB_104_1981}, is an experimentally verified altermagnet \cite{Krempasky_N_626_2024, Lee_PRL_132_2024, Osumi_PRB_109_2024} with an indirect band gap of about 1.4~eV at low temperature \cite{FerrerRoca_PRB_61_2000} and the Néel vector along $\langle 1\bar{1}00 \rangle$ \cite{Kriegner_PRB_96_2017, Liu_PRX_16_2026, Amin_N_636_2024}.
For this orientation, the Hall vector $\bm{h}=[0,0,h_z]$ is allowed by symmetry (magnetic point group $m'm'm$) \cite{GonzalezBetancourt_PRL_130_2023}.
The in-plane \ac{MAE}, however, is very small \cite{Komatsubara_JPSJ_18_1963}, and a reorientation of the Néel vector to $\langle 11\bar{2}0 \rangle$ would eliminate the Hall vector (magnetic point group $mmm$) \cite{GonzalezBetancourt_PRL_130_2023, Devaraj_PRM_8_2024}.
Even where it is allowed by symmetry, the \ac{AHE} is absent in intrinsic \ce{\alpha-MnTe} with the Fermi energy ($E_\text{F}$) in the band gap, because the \acl{BC} of the occupied states cancels out when integrated over the \acl{BZ} \cite{Attias_PRB_110_2024, GonzalezBetancourt_PRL_130_2023}.

As-grown \ce{\alpha-MnTe} is $p$-type owing to native defects \cite{Wasscher_PhD_1969, Chilcote_AFM_34_2024} and can show a small spontaneous \ac{AHC}, of the order of 0.01~S/cm in epitaxial films \cite{GonzalezBetancourt_PRL_130_2023} and between $10^{-5}$ and $10^{-3}$~S/cm in bulk crystals \cite{Liu_PRX_16_2026, Kluczyk_PRB_110_2024}, where it grows with the longitudinal conductivity \cite{Liu_PRX_16_2026}.
Shifting $E_\text{F}$ deeper into the valence band is therefore a promising route to a larger \ac{AHC} \cite{GonzalezBetancourt_PRL_130_2023, Devaraj_PRM_8_2024, Chen_PRB_114_2026, Takahashi_nQM_10_2025}.
Calculations show that the \ac{AHC} rises from zero at the valence band edge to about 35~S/cm within 0.05~eV of the edge and exceeds 370~S/cm about 0.9~eV below it \cite{Devaraj_PRM_8_2024}.

Holes have been added by elemental doping, for example with Na and Li \cite{Wasscher_PhD_1969, Panson_JINC_26_705_1964}.
Of these dopants, Li has the highest solubility \cite{Panson_JINC_26_705_1964, Zheng_SA_5_2019}.
Hall measurements at 80~K on \ce{Li$_x$Mn$_{1-x}$Te} with $x = 0.3\!-\!6$\% give about 0.7$-$0.9 holes per added Li atom, reaching a hole density of about $10^{21}$~cm$^{-3}$ \cite{Zheng_SA_5_2019}.
\citet{Zhang_arXiv_2512.00747_2025} found a positive Hall coefficient in both MnTe and 3\% Li-doped MnTe, together with a higher carrier density and a resistivity lower by about two orders of magnitude in the doped crystal, which indicates that Li adds itinerant holes.

Li doping, however, also changes the orientation of the Néel vector \cite{Moseley_PRM_6_2022, Yumnam_PRB_109_2024, Zhang_arXiv_2512.00747_2025}.
With 0.3$-$5\% Li, the Néel vector turns from the basal plane to within about $2\!-\!8^{\circ}$ of the $c$ axis at low temperature \cite{Moseley_PRM_6_2022}.
\Ac{DFT} calculations by \citet{Moseley_PRM_6_2022}, with Li treated in the virtual crystal approximation, show that the \ac{MAE}, defined as the energy difference between the Néel vector along $\langle 11\bar{2}0 \rangle$ and along $[0001]$, increases with Li content.
Inelastic neutron scattering, analysed with linear spin-wave theory, gives a single-ion anisotropy that favours the $c$ axis in Li-doped MnTe \cite{Yumnam_PRB_109_2024, Zhang_arXiv_2512.00747_2025}.
\citet{Moseley_PRM_6_2022} attributed the reorientation to the shift of $E_\text{F}$, whereas \citet{Yumnam_PRB_109_2024} attribute the change in anisotropy to magnetoelastic coupling combined with the charge alloying by Li.
Alignment of the Néel vector with $[0001]$ is expected to suppress the Hall vector by symmetry \cite{Devaraj_PRM_8_2024}, which defeats the purpose of tuning the \ac{AHC} by hole doping.

The electronic structure of \ce{\alpha-MnTe} near the top of the valence band is sensitive to the orientation of the Néel vector \cite{Moseley_PRM_6_2022, FariaJunior_PRB_107_2023}.
In the nonrelativistic band structure, the top of the valence band lies at the $A$ point and is fourfold degenerate, an orbital doublet for each spin projection \cite{Sandratskii_PSSB_104_1981}.
When the Néel vector turns out of the basal plane, \ac{SOC} splits these states by about 0.5~eV and reduces the band gap \cite{FariaJunior_PRB_107_2023}.
\citet{FariaJunior_PRB_107_2023} explain this splitting by the \ac{SOC} matrix elements $\pm i\lambda\cos\theta$ within the subspace of Te $p_x$, $p_y$ states with spin along the Néel vector, where $\lambda$ is the effective \ac{SOC} constant of the Te $p$ states and $\theta$ is the angle between the Néel vector and the $c$ axis.
\citet{FariaJunior_PRB_107_2023} proposed \ac{ARPES} on Li-doped MnTe as a test of this sensitivity.
\citet{Zhang_arXiv_2512.00747_2025} performed such a measurement on 3\% Li-doped MnTe, whose Néel vector lies along the $c$ axis, and found no notable doping-induced change in the band structure.
Their data, however, were taken at $k_z = 0$, where the \ac{SOC}-induced splitting of about 0.3~eV along $K\!-\!\Gamma\!-\!K$ \cite{Zhang_arXiv_2512.00747_2025, Osumi_PRB_109_2024} is the same for a Néel vector along $c$ and for an in-plane Néel vector probed along the $\Gamma\!-\!K$ line perpendicular to it, as our calculations show below.
For an in-plane Néel vector the splittings along the inequivalent $\Gamma\!-\!K$ and $\Gamma\!-\!K'$ lines differ \cite{Osumi_PRB_109_2024}, which can account for the different magnitudes reported in \ac{ARPES} studies \cite{Krempasky_N_626_2024, Osumi_PRB_109_2024}.
The $A$ point, where the largest change is expected, was not probed.

\begin{figure}
    \includegraphics{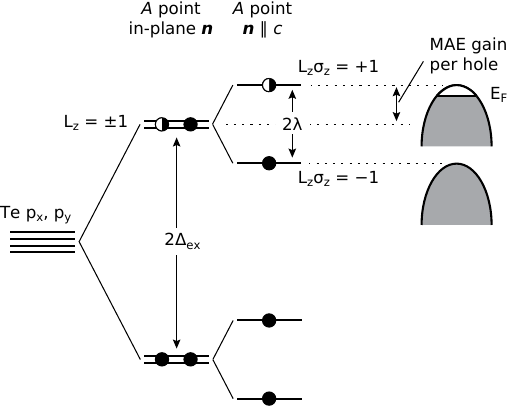}
    \caption{Energy level diagram of the valence band edge at the $A$ point for the Néel vector $\bm{n}$ in plane and along $c$, illustrating the first-order contribution of holes to the \ac{MAE}. States are counted per Te atom.}
    \label{fig:ene-level-diagram}
\end{figure}

We hypothesize that the orientation-dependent splitting of the $A$ point states, together with their occupation set by hole doping as illustrated in Fig.~\ref{fig:ene-level-diagram}, selects the easy axis.
The diagram counts states per Te atom.
In undoped MnTe both states of the Te $p_x$, $p_y$ pair at $A$ are occupied, so their first-order \ac{SOC} shifts are equal and opposite and cancel in the band energy \cite{Daalderop_PRB_41_1990}.
Only an anisotropy of second order in $\lambda$ remains.
Holes empty the upper state of the pair and thereby remove the cancellation, so each hole is expected to lower the energy by an amount proportional to $\lambda$.
Since the pair splits only when the Néel vector has a component along $c$ \cite{FariaJunior_PRB_107_2023}, this first-order term favours the $c$ axis, which is the orientation observed in Li-doped MnTe \cite{Moseley_PRM_6_2022}.
In transition metal dimers, a first-order contribution of this kind was found to be larger than the second-order ones \cite{Strandberg_NM_6_2007}, and if the same holds in MnTe, a small hole density can be enough to rotate the Néel vector out of the basal plane.

The first-order mechanism itself has been identified before.
It explains the switching to a perpendicular easy axis upon hole doping in two-dimensional ferromagnetic semiconductors, where the holes empty degenerate states at the valence band edge \cite{Euste_PRB_112_2025}, and it was proposed for the bulk ferromagnetic semiconductor \ce{(Ba,K)(Zn,Mn)2As2}, where holes in \ac{SOC}-split $p$-$d_{xz}$, $d_{yz}$ states would account for the measured perpendicular easy axis that Mn$^{2+}$ moments alone do not provide \cite{Sakamoto_AAEM_3_2021}.
The lifting of degeneracies near $E_\text{F}$ also contributes in metals, where it favours a perpendicular easy axis in Co multilayers when a degenerate level is half occupied \cite{Daalderop_PRB_50_1994}.
In a metal, however, only states for which $E_\text{F}$ falls between the split bands take part, and the size of this region of $k$ space is itself proportional to $\lambda$ for a degeneracy along a line and to $\lambda^2$ for a degeneracy at isolated points, so the anisotropy scales as $\lambda^2$ or $\lambda^3$ and is no larger than the second-order term \cite{Lessard_PRB_56_1997}.
In a doped semiconductor the number of holes in the split states is set by doping and does not depend on $\lambda$, so the anisotropy remains linear in $\lambda$ as long as the hole pocket is small compared with the splitting.
To our knowledge, this mechanism has been discussed only for ferromagnets.
Here we show that it also operates in the compensated altermagnet \ce{\alpha-MnTe}, where the split states lie at the zone boundary point $A$ and the holes turn the Néel vector to the $c$ axis, an orientation in which symmetry forbids the \ac{AHE}.
We then give the symmetry conditions under which doping favours such an orientation in other compensated collinear magnets.

\section{Methods}

Calculations were performed with \ac{DFT} as implemented in VASP \cite{Kresse_PRB_54_1996, Kresse_CMS_6_1996}, using the \ac{PBE} exchange-correlation functional \cite{Perdew_PRL_77_1996} and projector augmented-wave potentials \cite{Blochl_PRB_50_1994, Kresse_PRB_59_1999}.
The lattice parameters were fixed at the 4~K values of the powder sample in Table~I of Ref.~\cite{Moseley_PRM_6_2022} ($a = 4.1216$~\AA, $c = 6.6517$~\AA).
The \ac{MAE} and the band structures of the primitive cell were calculated with the Mn\_sv\_GW and Te\_sv\_GW potentials and a plane wave cutoff of 385~eV, and the supercells, as well as the primitive cells compared with them, with the Mn\_pv, Te and Li potentials and a cutoff of 270~eV.
Magnetic moments were initialized in an A-type \ac{AFM} configuration with $\pm5~\mu_\text{B}$ per Mn atom.
Since \ac{DFT} underestimates the band gap, a Hubbard correction was added to the Mn $3d$ states in the formulation of \citet{Dudarev_PRB_57_1998}.
We used $U_\text{eff} = 1$~eV for the \ac{MAE}, as a compromise between opening the band gap and keeping the order of the competing valence band maxima, and $U_\text{eff} = 2$~eV for the supercells, to widen the band gap so that any states introduced by Li in it would be visible.
To test this choice, band structures of the primitive cell with \ac{SOC} were also calculated for $U_\text{eff}$ between 0 and 4~eV and with the r$^2$SCAN functional \cite{Furness_JPCL_11_2020, Sun_PRL_115_2015} without a Hubbard correction, from self-consistent densities on a $\Gamma$-centred $12\times 12\times 7$ mesh.
Self-consistent \ac{PBE} calculations at fixed atomic positions used the tetrahedron method with Bl\"{o}chl corrections \cite{Blochl_PRB_49_1994}.

The electronic part of the \ac{MAE}, $E_\text{el} = E_{[0001]} - E_{[1\bar{1}00]}$ per formula unit, was obtained from the total energies of separate self-consistent calculations with \ac{SOC} for each orientation of the Néel vector, on a $\Gamma$-centred $24\times 24\times 15$ mesh without symmetry reduction, which proved essential.
It does not include the magnetic dipole-dipole interaction.
The resulting \ac{MAE} is converged to within 1$-$2~$\mu$eV/f.u.

Hole doping was modelled implicitly by removing electrons, with a compensating uniform background charge.
The Li-doped supercell was constructed from a $4\times 4\times 3$ supercell of the primitive cell (192 atoms) by placing six Li atoms on Mn sites according to the special quasirandom structure approach \cite{Zunger_PRL_65_1990}.
The resulting \ce{Li6Mn90Te96} structure has three Li atoms on each magnetic sublattice, so that the Mn moments remain compensated in the whole supercell.
For interstitial Li, six Li atoms were added on the 2d sites of the undoped supercell with the same approach, three on each of the two 2d subsets (\ce{Li6Mn96Te96}), and this structure was relaxed but not used in the band structure calculations with \ac{SOC}.
Each 2d site has three Mn neighbours of each sublattice, so the Mn moments again remain compensated.
The supercells kept the lattice parameters of the primitive cell, and only the internal coordinates were relaxed, without \ac{SOC} and with a Gaussian smearing of 0.05~eV, to forces below 0.01~eV/\AA.
Replacing Mn by Li makes all diagonal components of the stress more negative by 2~kbar at most, so the supercell tends to contract slightly, consistent with the slightly smaller lattice parameter $a$ measured at 5\% Li \cite{Moseley_PRM_6_2022}.
The band structures with \ac{SOC} for both orientations of the Néel vector were unfolded with the fold2Bloch package \cite{Rubel_PRB_90_2014}.
Changes in the spatial extent of the states due to Li doping were compared using the \acl{IPR} $\sum_\alpha \rho_\alpha^2/(\sum_\alpha \rho_\alpha)^2$, where $\rho_\alpha$ is the weight of a state on atomic site $\alpha$ and the sums run over all $N$ sites \cite{Murphy_PRB_83_2011}.

\section{Results and discussion}

\begin{figure}
    \includegraphics{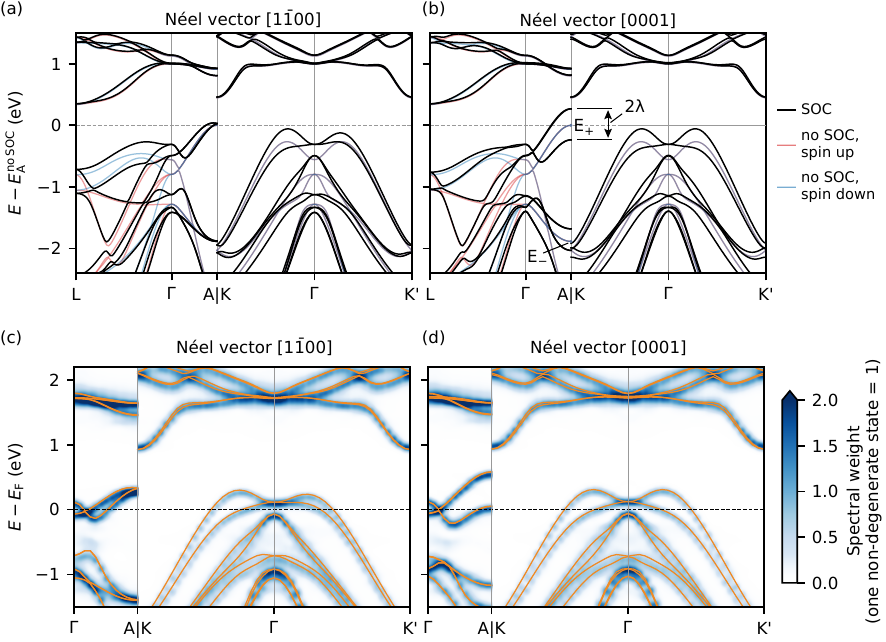}
    \caption{(a,b) Band structure of the primitive cell ($U_\text{eff}=1$~eV) with different Néel vector orientations with \ac{SOC} (black lines) and without \ac{SOC} (semi-transparent coloured lines). (c,d) Band structure of the \ce{Li6Mn90Te96} supercell ($U_\text{eff}=2$~eV) with \ac{SOC} for different Néel vector orientations, unfolded to the primitive cell. Orange lines show the bands of the primitive cell with the same number of holes per formula unit, calculated with the same settings.}
    \label{fig:band-struct}
\end{figure}

To understand the origin of the \ac{MAE} and its sensitivity to $p$-type carriers, we first examine how the top of the valence band depends on the orientation of the Néel vector [Fig.~\ref{fig:band-struct}(a,b)].
These band structures were calculated with $U_\text{eff} = 1$~eV, which opens the band gap while giving the correct order of the two competing valence band maxima, one at the $A$ point and the other between $\Gamma$ and $K$.
For the in-plane Néel vector, the maxima near $\Gamma$ are not all equivalent \cite{Hajlaoui_AM_36_2024}.
In Fig.~\ref{fig:band-struct}(a), the $\Gamma\!-\!K$ line runs perpendicular to the Néel vector and the $\Gamma\!-\!K'$ line at $30^\circ$ to it, and the maximum on $\Gamma\!-\!K$ lies 70~meV above that on $\Gamma\!-\!K'$.
The maximum near $\Gamma$ competing with that at $A$ and quoted below is the one on $\Gamma\!-\!K$.
\Ac{SOC} splits the top pair of bands at these maxima by 0.31~eV on $\Gamma\!-\!K$ and by 0.15~eV on $\Gamma\!-\!K'$, whereas for the Néel vector along $c$ the splitting is 0.31~eV on both [Fig.~\ref{fig:band-struct}(b)].
These values are close to the splittings measured along $\Gamma\!-\!K$, about 0.3~eV in an undoped single crystal \cite{Osumi_PRB_109_2024} and in 3\% Li-doped MnTe with the Néel vector along $c$ \cite{Zhang_arXiv_2512.00747_2025}, and 0.15~eV at 50~K in undoped films, where \ac{ARPES} with a beam spot larger than 100~$\mu$m averages over magnetic domains with different in-plane orientations of the Néel vector \cite{Hajlaoui_AM_36_2024}.
Our calculation places the maximum at $A$ 0.10~eV above the one near $\Gamma$, at the lower bound of the separation measured by \ac{ARPES} \cite{Osumi_PRB_109_2024}.
\Ac{PBE} without a Hubbard correction places the maximum at $A$ 0.14~eV above the one near $\Gamma$, as shown in Fig.~\ref{figSI:band_edges_vs_U} of the \ac{SM} \cite{Rubel_SM_alphaMnTe_2026}, but closes the band gap, with the top of the valence band near $A$ above the bottom of the conduction band at $L$.
The larger values of $U$, from 4 to 5~eV, used in the literature \cite{Kriegner_PRB_96_2017, Moseley_PRM_6_2022, Mazin_PRB_110_2024, Takahashi_nQM_10_2025, Hajlaoui_AM_36_2024} open the band gap further, towards the experimental value, but they also raise the maximum near $\Gamma$ to within 20~meV of the one at $A$, or even above it (Fig.~\ref{figSI:band_edges_vs_U}).
The Hubbard correction lowers the occupied Mn $3d$ states and, through hybridization, the valence band states by an amount that grows with their Mn $3d$ weight.
This weight is larger at $A$ than near $\Gamma$, so the states at $A$ move down faster as $U$ increases.
The r$^2$SCAN functional \cite{Furness_JPCL_11_2020, Sun_PRL_115_2015} gives a considerably wider band gap without a Hubbard correction and the correct order of the valence band maxima, with the one at $A$ 0.09~eV higher (Fig.~\ref{figSI:band_edges_vs_U}), but its computational cost is prohibitive for the supercells and for the \ac{MAE}, which requires dense $k$ meshes.
The combination of \ac{PBE} with $U_\text{eff} = 1$~eV is therefore a compromise for the study of the \ac{MAE}.

Without \ac{SOC}, the band structure does not depend on the orientation of the Néel vector \cite{FariaJunior_PRB_107_2023}, and the states at the top of the valence band at $A$ are spin degenerate [Fig.~\ref{fig:band-struct}(a,b)].
With the Néel vector in the basal plane, which breaks the rotation symmetry about $c$, \ac{SOC} splits these four states only in second order, by about 1~meV [Fig.~\ref{fig:band-struct}(a)], whereas with the Néel vector along $c$ it splits them into two pairs separated by 0.5~eV [Fig.~\ref{fig:band-struct}(b)].
\citet{FariaJunior_PRB_107_2023} extended the $k\cdot p$ model of the valence band top at $A$ \cite{Sandratskii_PSSB_104_1981} with \ac{SOC} and showed that \ac{SOC} splits these states at first order only when the Néel vector has a component along $c$.
\citet{Takahashi_nQM_10_2025} gave the effective Hamiltonian at $A$ explicitly, but only for in-plane Néel vectors and within the top group of four states, where \ac{SOC} opens a gap of only 3~meV.
Since neither work gives the energy levels for both orientations, we derive them from a model of the two Te $p_x$, $p_y$ levels at $A$ [$E_+$ and $E_-$ in Fig.~\ref{fig:band-struct}(b)] and the coupling between them.

We start from a tight-binding model of the Te $5p$ and Mn $3d$ states with nearest-neighbour $p$-$d$ hopping in the Slater-Koster form \cite{Slater_PR_94_1954, Masek_JPCSSP_20_1987}, without \ac{SOC} and with parameters fitted to the \ac{DFT} levels at $A$.
At the $A$ point, the Te $p_z$ and Mn $d_{z^2}$ states decouple exactly from the Te $p_x$, $p_y$ states, and the $p_x$ and $p_y$ channels decouple from each other with identical levels.
The states of the two Te sites combine into $(|A\rangle \pm i|B\rangle)/\sqrt{2}$, each of which couples to only one of the two Mn atoms (Mn2 for the plus sign and Mn1 for the minus sign), so that spin and sublattice combination are locked in each level \cite{FariaJunior_PRB_107_2023, Takahashi_nQM_10_2025}.
Of the two Mn $3d$ orbitals that couple to each combination, only one linear combination, $d_h$, hybridizes with it, and dropping the orthogonal one changes the levels by less than 2~meV.
The two resulting levels $E_+$ and $E_-$, dominated by Te $p_x$, $p_y$ states, have a Te weight $Z \approx 0.77$.
Although the starting model has no direct Te-Te hopping, the Te-Mn-Te hopping paths can be replaced by an effective spin-dependent coupling $\Delta_\text{ex}$ between Te$_A$ and Te$_B$, which connects Te$_A\,p_x$ only to Te$_B\,p_x$ and Te$_A\,p_y$ only to Te$_B\,p_y$, together with an effective site energy $E_0$ that differs from the bare Te $p_x$, $p_y$ level.
Because the two Te combinations couple to Mn sublattices with opposite moments, this coupling carries the antiparallel order of the Mn sublattices.
With $E_0 = (E_+ + E_-)/2$ and $\Delta_\text{ex} = (E_+ - E_-)/2$, a model of the $p_x$, $p_y$ states of Te$_A$ and Te$_B$ alone has the levels $E_\pm$ by construction.

We then add the on-site \ac{SOC} of Te, which within the $p_x$, $p_y$ states reduces to the term $L_z\sigma_z$, with $L_z$ the component of the orbital angular momentum along $c$, because the in-plane components connect $p_x$ and $p_y$ only to $p_z$ \cite{FariaJunior_PRB_107_2023}.
At the $A$ point, in the basis (Te$_A\,p_x\!\uparrow$, Te$_A\,p_x\!\downarrow$, Te$_A\,p_y\!\uparrow$, Te$_A\,p_y\!\downarrow$~$|$ Te$_B\,p_x\!\uparrow$, Te$_B\,p_x\!\downarrow$, Te$_B\,p_y\!\uparrow$, Te$_B\,p_y\!\downarrow$), the model with \ac{SOC} reads
\begin{equation}
    H = 
        E_0 I_8 - 
        \Delta_\text{ex} \tau_y \otimes I_2 \otimes (\bm{n}\cdot\bm{\sigma}) + 
        \lambda\, I_2 \otimes L_z \otimes \sigma_z ,
    \label{eq:toy}
\end{equation}
where $\tau_y$ and $\bm{\sigma}$ are Pauli matrices acting on the site index (Te$_A$, Te$_B$) and on the spin, $L_z = \left(\begin{smallmatrix} 0 & -i \\ i & 0 \end{smallmatrix}\right)$ in the basis ($p_x$, $p_y$), $I_n$ is the identity matrix of size $n$, Te$_A$ and Te$_B$ are at the fractional coordinates $(\tfrac13,\tfrac23,\tfrac14)$ and $(\tfrac23,\tfrac13,\tfrac34)$, and $\bm{n}$ points along the moment of the Mn atom at the origin.
The site energy $E_0$ lies at the centre of gravity of the Te $p_x$, $p_y$ level and the Mn $3d$ level that hybridizes with it, weighted by the Te and Mn shares of the states, because the upward shift of one level by the majority $3d$ states below it and the downward shift of the other by the minority $3d$ states above it cancel in the midpoint.
The coupling $\Delta_\text{ex}$ arises from level repulsion.
Hybridization with the majority $3d$ states of a Mn sublattice shifts the coupled Te states with spins parallel to the Mn moments upward in energy.
Conversely, hybridization with its minority $3d$ states shifts the coupled Te states with antiparallel spins downward in energy.
The exchange term has the form allowed by symmetry found by \citet{Takahashi_nQM_10_2025}, and the imaginary elements of $\tau_y$ come from the Bloch phases of the Te$_A$ and Te$_B$ states at $A$.
The effective \ac{SOC} constant $\lambda = Z\lambda_\text{Te}$ is that of the Te $5p$ states, $\lambda_\text{Te}$ in the form $\lambda_\text{Te}\bm{L}\cdot\bm{\sigma}$ \cite{FariaJunior_PRB_107_2023}, reduced by the Te weight $Z$, so that $2\lambda$ is the first-order splitting of the top group for $\bm{n} \parallel c$ [Fig.~\ref{fig:band-struct}(b)], as in Fig.~\ref{fig:ene-level-diagram}.
Within the states with spin along $\bm{n}$, the last term of Eq.~(\ref{eq:toy}) reduces to the matrix elements $\pm i\lambda\cos\theta$ between $p_x$ and $p_y$, where $\theta$ is the angle between $\bm{n}$ and the $c$ axis, as in the $k\cdot p$ model of \citet{FariaJunior_PRB_107_2023}.

With the levels of Fig.~\ref{fig:band-struct}(b), the model gives $\Delta_\text{ex} = 0.94$~eV and $\lambda = 0.25$~eV.
The splitting of the top group that fixes $\lambda$ agrees with the value of about 0.5~eV obtained by \citet{FariaJunior_PRB_107_2023}.
As a cross-check, the Te-only tight-binding model of \citet{Takahashi_nQM_10_2025}, fitted to Wannier-function matrix elements from \ac{DFT} calculations with $U = 4$~eV and $J = 0.9$~eV, has a Te \ac{SOC} constant of 0.22~eV in the convention used here.
For $\bm{n} \parallel c$ the model splits the group at $E_-$ by the same $2\lambda$ as the top group, whereas \ac{DFT} gives 0.35~eV [Fig.~\ref{fig:band-struct}(b)], so the smaller splitting of this group lies beyond the model.
If the electronic part of the \ac{MAE} is approximated by the band energy, each hole at the top of the valence band at $A$ contributes to it, in the limit of low hole density and to first order in $\lambda/\Delta_\text{ex}$,
\begin{equation}
    E_\text{el}(\theta) \approx -\lambda|\cos\theta| .
    \label{eq:mae-hole}
\end{equation}
For $\bm{n} \parallel c$ this is 0.25~eV in magnitude, half the splitting of the top group.
Corrections of second order in $\lambda/\Delta_\text{ex}$ are small, at most 0.03~eV at $\theta = 0$, and comparable to the contributions of the couplings the model leaves out.
At about $10^{-3}$ holes per formula unit, $2\times10^{19}$~cm$^{-3}$, the contribution of the holes becomes comparable to the measured energy difference between the out-of-plane and in-plane orientations of the Néel vector, $250 \pm 60$~$\mu$eV/f.u., obtained as $DS^2$ from the single-ion anisotropy $D = 40 \pm 10$~$\mu$eV deduced from \ac{AFM} resonance with $S = 5/2$ \cite{Dzian_PRB_112_2025}, which includes the magnetic dipole-dipole term.
This estimate assumes that every hole gains the full first-order energy, which holds only while the Fermi energy stays close to the top of the valence band, and therefore neglects the filling of the bands.
A more accurate hole density at which the anisotropy changes sign is obtained below from \ac{DFT} total energies.
The first-order contribution of the holes can therefore rotate the Néel vector out of the basal plane at hole densities of the order of $10^{19}$~cm$^{-3}$, as hypothesized above.
This holds provided that Li on Mn sites supplies holes without changing the dispersion and the relative positions of the valence band maxima, so that doping amounts to a rigid shift of the Fermi energy.

We now test the effect of Li on the host band structure explicitly.
Neutron diffraction has placed Li not on Mn sites but on the interstitial 2d site \cite{Moseley_PRM_6_2022} or on the Te site \cite{Zhang_arXiv_2512.00747_2025}.
Li on a Te site would add electrons rather than holes, contrary to the measured hole densities, so we did not model it.
Li on interstitial 2d sites, modelled by the \ce{Li6Mn96Te96} supercell with six Li atoms added to undoped MnTe, also adds electrons, which occupy the conduction band.
Li on a Mn site, in contrast, fits the lattice well: the relaxed Li-Te distances of 2.87$-$2.96~\AA\ stay close to the Mn-Te distance of 2.90~\AA, and no atom moves by more than 0.1~\AA.
We unfold the bands of the \ce{Li6Mn90Te96} supercell, in which Li occupies 6 of the 96 Mn sites (6.25\%), to the primitive cell [Fig.~\ref{fig:band-struct}(c,d)].
The supercells were calculated with $U_\text{eff} = 2$~eV instead of 1~eV, which widens the band gap for the Néel vector along $c$ from 0.08 to 0.33~eV, and no states appear in this gap, showing that Li on Mn sites introduces no gap states.
The valence band states keep their dispersion and Bloch character, in particular at the top of the valence band, where both the fourfold degenerate level at $A$ for the in-plane Néel vector and its splitting into two twofold degenerate levels for the Néel vector along $c$ are retained (compare Fig.~\ref{figSI:unfolded_overlaid_Mn96Te96} for the undoped supercell in the \ac{SM}).
The \acl{IPR} of the valence band states is also close to that in the undoped supercell (Figs.~\ref{figSI:ipr_Mn96Te96} and \ref{figSI:ipr_Li6Mn90Te96} in the \ac{SM}).
The disorder introduced by Li affects mainly the conduction band, as seen from the larger \acl{IPR} and the more blurred Bloch character of its states.
The Fermi energy lies in the valence band, as expected for hole doping.
The bands of the primitive cell with the same number of holes, 0.0625 per formula unit, follow the unfolded bands near the Fermi energy without any shift, with each calculation aligned to its own Fermi energy.
Li on Mn sites therefore acts as an acceptor that shifts the Fermi energy rigidly into the valence band of the host, which justifies modelling Li doping by removing electrons from the primitive cell, in place of the virtual crystal approximation used in earlier calculations of the anisotropy of Li-doped MnTe \cite{Moseley_PRM_6_2022, Yumnam_PRB_109_2024}.

We now turn to the \ac{MAE} (Table~\ref{tab:mae_vs_holes}).
Without holes, $E_\text{el}$ favours the Néel vector in the basal plane, whereas the difference between the two in-plane directions lies within the convergence of the calculation.
Earlier \ac{DFT} calculations with $U$ of 4$-$5~eV disagree on the sign of this anisotropy: \citet{Moseley_PRM_6_2022} found the $c$ axis favoured by about 180~$\mu$eV/f.u., whereas \citet{Kriegner_PRB_96_2017} found the basal plane favoured by 55~$\mu$eV/f.u., as did \citet{Chen_PRB_114_2026}.
The anisotropy is small and sensitive to numerical settings.
In our calculations it falls from 29 to 17~$\mu$eV/f.u. as the $k$ mesh is refined from $12\times12\times7$ to $24\times24\times15$, and a calculation that uses the crystal symmetry gives $-183$~$\mu$eV/f.u. on the coarser mesh, with the $c$ axis favoured.
The measured anisotropy of $250 \pm 60$~$\mu$eV/f.u. \cite{Dzian_PRB_112_2025}, less the dipole-dipole term of 68~$\mu$eV/f.u. \cite{Kriegner_PRB_96_2017}, leaves about 180~$\mu$eV/f.u. for the electronic part, an order of magnitude greater than our value at $U_\text{eff} = 1$~eV.

\begin{table}
    \caption{Electronic part of the \ac{MAE}, $E_\text{el} = E_{[0001]} - E_{[1\bar{1}00]}$, the in-plane anisotropy $E_{[11\bar{2}0]} - E_{[1\bar{1}00]}$, and the change of $E_\text{el}$ per hole relative to the undoped cell, from \ac{DFT} total energies with \ac{SOC} (\ac{PBE}+$U$, $U_\text{eff} = 1$~eV) for the primitive cell with $h$ holes per formula unit.}
    \label{tab:mae_vs_holes}
    \begin{ruledtabular}
    \begin{tabular}{ccccc}
        $h$ & Holes & $E_\text{el}$ & $E_{[11\bar{2}0]} - E_{[1\bar{1}00]}$ & $[E_\text{el}(h) - E_\text{el}(0)]/h$ \\
        (f.u.$^{-1}$) & (cm$^{-3}$) & ($\mu$eV/f.u.) & ($\mu$eV/f.u.) & (eV) \\
        \hline
        0 & 0 & 17 & $-1$ & --- \\
        $1\times10^{-4}$ & $2.0\times10^{18}$ & $-8$ & $-1$ & $-0.25$ \\
        $3\times10^{-4}$ & $6.1\times10^{18}$ & $-47$ & $-4$ & $-0.21$ \\
        $1\times10^{-3}$ & $2.0\times10^{19}$ & $-138$ & $-3$ & $-0.15$ \\
        $3\times10^{-3}$ & $6.1\times10^{19}$ & $-342$ & $-1$ & $-0.12$ \\
        $1\times10^{-2}$ & $2.0\times10^{20}$ & $-670$ & 0 & $-0.07$ \\
        $3\times10^{-2}$ & $6.1\times10^{20}$ & $-1060$ & 3 & $-0.04$ \\
        $6.25\times10^{-2}$ & $1.3\times10^{21}$ & $-977$ & $-14$ & $-0.02$ \\
    \end{tabular}
    \end{ruledtabular}
\end{table}

With holes, $E_\text{el}$ changes sign already below $10^{-4}$ holes per formula unit ($2\times10^{18}$~cm$^{-3}$) and stays negative at all higher hole densities in Table~\ref{tab:mae_vs_holes}.
At the lowest hole density the change of $E_\text{el}$ per hole agrees with the first-order value $-\lambda$ of Eq.~(\ref{eq:mae-hole}), where the model applies.
At higher densities the gain per hole decreases.
For $\bm{n} \parallel c$ the holes remain in the upper of the two levels split by $2\lambda$ at $A$ up to $3\times10^{-3}$ holes per formula unit, where the Fermi energy reaches the midpoint of the splitting, and the lower level starts to empty only above $3\times10^{-2}$ holes per formula unit.
The decrease at lower densities comes instead from the filling of the bands.
Namely, for $\bm{n} \parallel c$ all holes occupy the twofold degenerate upper level, and the Fermi energy lies 0.15~eV below the top at $10^{-3}$ holes per formula unit, against 0.05~eV for the in-plane Néel vector, whose top level at $A$ remains fourfold degenerate.
From about $3\times10^{-3}$ holes per formula unit the holes also reach the competing maxima near $\Gamma$, 0.10~eV below the one at $A$ at $U_\text{eff} = 1$~eV.
Since the measured separation is at least as large \cite{Osumi_PRB_109_2024}, these maxima may start to fill in MnTe only at higher hole densities than in the calculation.

The magnetic dipole-dipole interaction, which is not part of the \ac{DFT} total energy, favours the basal plane by 68$-$76~$\mu$eV/f.u. \cite{Kriegner_PRB_96_2017, Moseley_PRM_6_2022} and moves the change of sign to about $10^{19}$~cm$^{-3}$.
Taking instead the measured anisotropy of 250~$\mu$eV/f.u., which includes the dipole-dipole term \cite{Dzian_PRB_112_2025}, as the undoped value and adding the change of $E_\text{el}$ from Table~\ref{tab:mae_vs_holes}, the total anisotropy changes sign at $(3\!-\!5)\times10^{19}$~cm$^{-3}$, just below the $5.5\times10^{19}$~cm$^{-3}$ measured at 0.3\% Li \cite{Zheng_SA_5_2019}, the lowest Li content at which the Néel vector was found to have left the basal plane \cite{Moseley_PRM_6_2022}.
For the in-plane Néel vector, this hole density places $E_\text{F}$ only 0.06$-$0.09~eV below the top of the valence band.
Near the valence band edge, the \ac{AHC} calculated by \citet{Devaraj_PRM_8_2024} is of the order of 35~S/cm, although with $U = 3$~eV, for which their valence band maximum lies at $\Gamma$, so hole doping can raise the \ac{AHC} only to this order before the Néel vector leaves the basal plane.
At 5\% Li, which supplies 0.035$-$0.045 holes per formula unit \cite{Zheng_SA_5_2019}, $E_\text{el}$ lies about 1050~$\mu$eV/f.u. below its undoped value.
The measured anisotropy changes over the same range by about 750~$\mu$eV/f.u., from 250~$\mu$eV/f.u. in favour of the basal plane in pure MnTe \cite{Dzian_PRB_112_2025} to 500~$\mu$eV/f.u. in favour of the $c$ axis at 5\% Li \cite{Yumnam_PRB_109_2024}.
The virtual crystal calculations of \citet{Moseley_PRM_6_2022} give a change of about 1160~$\mu$eV/f.u. over the same range, close to ours.
\citet{Yumnam_PRB_109_2024} attributed the excess of the calculated change over the measured one to the virtual crystal approximation, but the rigid shift of the Fermi energy, which avoids this approximation, gives an excess of the same magnitude.
Both experimental values rest on spin models.
Namely, the single-ion term of pure MnTe is deduced from the \ac{AFM} resonance frequency with exchange constants taken from neutron scattering \cite{Dzian_PRB_112_2025}, and that at 5\% Li from a spin-wave fit of powder neutron spectra that uses exchange constants from \ac{DFT} and sets the single-ion term of pure MnTe to zero \cite{Yumnam_PRB_109_2024}.
Neutron scattering on pure MnTe has given single-ion terms that differ by a factor of two, which suggests that their error bars are underestimated \cite{Dzian_PRB_112_2025}, so the measured change, which moreover combines different samples, is itself only an estimate.

Our calculations neglect the change of the lattice parameters with Li content, but it is rather small.
At 4~K, the measured ratio $c/a$ rises only from 1.614$-$1.618 in pure MnTe to 1.621 at 5\% Li, while the volume per formula unit decreases by 0.4$-$0.6\% \cite{Moseley_PRM_6_2022}.
Quasiparticle self-consistent $GW$ calculations show that the valence band maximum near $A$ rises relative to the competing one near $\Gamma$ both as $c/a$ increases and as the lattice parameter $a$ decreases at fixed $c/a$ \cite{FariaJunior_PRB_107_2023}, so the lattice response to Li, if anything, keeps the holes at $A$ and does not affect the reorientation of the Néel vector.

\section{Conclusions}

Hole doping beyond a few $10^{19}$~cm$^{-3}$ cannot be used to enhance the \ac{AHC} of \ce{\alpha-MnTe}, because the holes turn the Néel vector $\bm{n}$ to $[0001]$, where symmetry forbids the Hall vector \cite{Devaraj_PRM_8_2024}.
At first glance, this looks like a peculiarity of the electronic structure of \ce{\alpha-MnTe}, and in other materials the first-order response of the \ac{MAE} to doping might instead stabilize a Néel vector orientation that allows the \ac{AHE}.
The first-order term, however, comes only from band edge states that carry an unquenched orbital angular momentum, typically an orbital doublet that is degenerate without \ac{SOC} \cite{Euste_PRB_112_2025}.
When the crystal is uniaxial and the doublet is spin-polarized and protected by the principal rotation axis $C_m$ ($m\geq3$), in the little group of its $\bm{k}$ point, as at $A$ in \ce{\alpha-MnTe}, \ac{SOC} splits it in first order only through the component of the orbital angular momentum along this axis.
The splitting then grows with the projection of $\bm{n}$ on the axis [Eq.~(\ref{eq:mae-hole})] and appears only in second order for $\bm{n}\perp C_m$, so holes, which empty the upper level (or electrons, which fill the lower one), favour $\bm{n}\parallel C_m$.
A finite Hall vector, by contrast, requires $\bm{n}$ to deviate from the axis, because for $\bm{n}$ along it the rotation confines the Hall vector to the axis and the operations that exchange the two magnetic sublattices reverse its component along the axis.
Thus, in a compensated collinear magnet that is insulating when undoped and whose band edge is such a doublet, carriers introduced by doping favour the Néel vector orientation in which symmetry forbids the Hall vector.

\begin{acknowledgments}
The authors acknowledge funding provided by the Natural Sciences and Engineering Research Council of Canada under the Alliance International Grants ALLRP 613892-25. Computing resources were provided by the Digital Research Alliance of Canada. The authors used Claude (Anthropic) for auditing purposes and cross-checking of data, and take full responsibility for the content of the manuscript.
\end{acknowledgments}

\section*{Data availability}

The data that support the findings of this article are openly available \cite{Rubel_Zenodo_alphaMnTe_2026}.

\bibliography{bibliography}

\clearpage
\acresetall 

\renewcommand\thesection{S\arabic{section}}
\renewcommand\thefigure{S\arabic{figure}}
\renewcommand\thetable{S\arabic{table}}
\renewcommand\theequation{S\arabic{equation}}
\renewcommand\thepage{S\arabic{page}}
\setcounter{section}{0}
\setcounter{figure}{0}
\setcounter{table}{0}
\setcounter{equation}{0}
\setcounter{page}{1}

\begin{center}
    {\large\textbf{Supplementary material}}\\[12pt]
    {\large Magnetocrystalline anisotropy and N\'{e}el vector reorientation driven by first-order spin-orbit splitting in $p$-type altermagnetic $\alpha$-MnTe}\\[12pt]
    Oleg Rubel$^{1}$, Marine Balanant$^{2}$, and Xavier Rocquefelte$^{2}$\\[6pt]
    {\small\itshape
    $^{1}$Department of Materials Science and Engineering, McMaster University, 1280 Main Street West, L8S 4L8, Hamilton, Ontario, Canada\\
    $^{2}$Univ Rennes, CNRS, Institut des Sciences Chimiques de Rennes -- UMR 6226, F-35000 Rennes, France}
\end{center}
\suppressfloats[t] 

\vspace{12pt}

\begin{figure}[ht]
    \centering
    \includegraphics{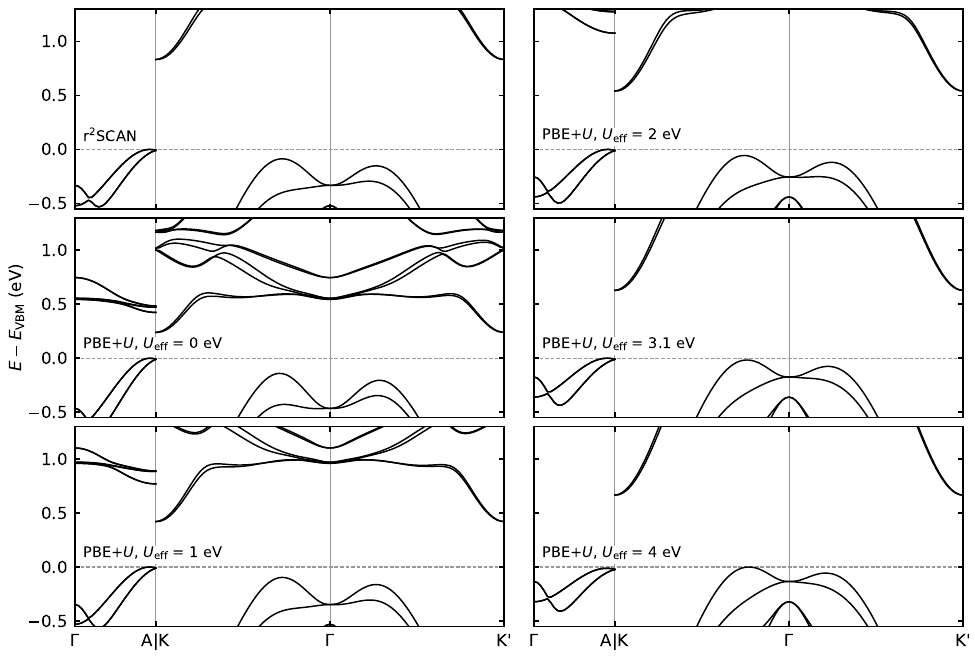}
    \caption{Band structures with \acl{SOC} calculated with r$^2$SCAN and with \ac{PBE} and a Hubbard correction at several values of $U_\text{eff}$, with the Néel vector along $[1\bar{1}00]$. The $\Gamma\!-\!K$ and $\Gamma\!-\!K'$ lines run along $[11\bar{2}0]$ and $[2\bar{1}\bar{1}0]$, perpendicular to the Néel vector and at $30^\circ$ to it, respectively. For $U_\text{eff} = 0$ the conduction band at $L$ lies 0.03~eV below the valence band maximum, so there is no gap.}
    \label{figSI:band_edges_vs_U}
\end{figure}

\begin{figure}[ht]
    \centering
    \includegraphics{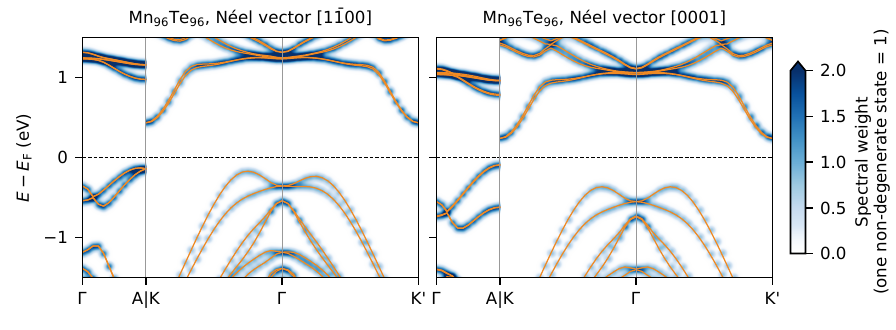}
    \caption{Unfolded band structure of the undoped \ce{Mn96Te96} supercell with the Néel vector $\bm{n}$ along $[1\bar{1}00]$ (left) and $[0001]$ (right), \ac{PBE}+$U$ with $U_\text{eff} = 2$~eV. The zero of energy is the Fermi energy of the calculation, which lies in the gap. Thin orange lines are the bands of the primitive cell calculated with the same settings, shifted to align the valence band maxima.}
    \label{figSI:unfolded_overlaid_Mn96Te96}
\end{figure}

\begin{figure}[ht]
    \centering
    \includegraphics{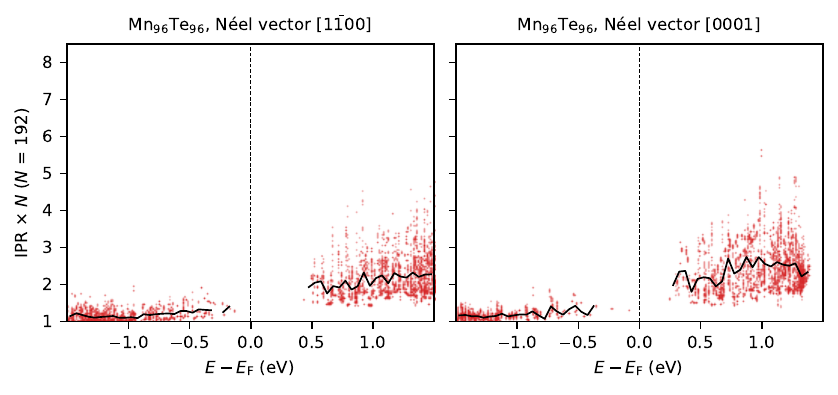}
    \caption{\Acl{IPR} of the states of the undoped \ce{Mn96Te96} supercell with $\bm{n}$ along $[1\bar{1}00]$ (left) and $[0001]$ (right), \ac{PBE}+$U$ with $U_\text{eff} = 2$~eV. Dots are individual states on the $3\times3\times2$ supercell mesh, the line is their mean in energy bins.}
    \label{figSI:ipr_Mn96Te96}
\end{figure}

\begin{figure}[ht]
    \centering
    \includegraphics{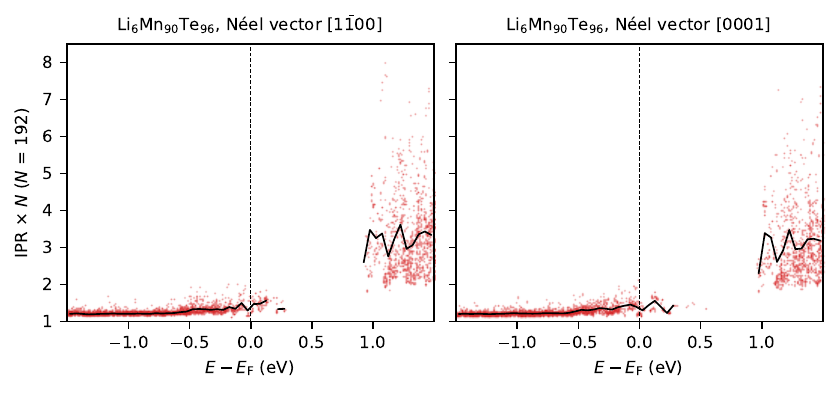}
    \caption{\Acl{IPR} of the states of the Li-doped \ce{Li6Mn90Te96} supercell with $\bm{n}$ along $[1\bar{1}00]$ (left) and $[0001]$ (right), \ac{PBE}+$U$ with $U_\text{eff} = 2$~eV. Dots are individual states on the $3\times3\times2$ supercell mesh, the line is their mean in energy bins.}
    \label{figSI:ipr_Li6Mn90Te96}
\end{figure}

\end{document}